\documentclass[aps,prb,reprint,10pt,superscriptaddress,floatfix,citeautoscript]{revtex4-2}

\usepackage[utf8]{inputenc}
\usepackage[T1]{fontenc}
\usepackage{textcomp} %% provides additional text symbols

\usepackage{amsmath}   %% basic math formatting
\usepackage{amssymb}   %% this does nothing without amsfonts?
\usepackage{physics}   %% various physics notation, e.g. bra-ket
\usepackage{bm}        %% bold math symbols, e.g. greek letters which do not have a \mathbf
\usepackage{mathrsfs}  %% \mathsf font
\usepackage{mathtools} %% additional features to amsmath, e.g. dcases environment
\newcommand*{\diff}{\mathop{}\!\mathrm{d}} %% differential operator
\allowdisplaybreaks

\usepackage{graphicx} %% additional control of \includegraphics, extension of {graphics}
\graphicspath{ {./Figures/} }

\usepackage{subfigure} %% deprecated, should be replaced with {subcaption}

\usepackage{tabularx} %% extension of {tabular} with adjustable-width columns
\usepackage{booktabs} %% internal optimizations and additional control of table environments
\usepackage{multirow} %% create tabular cells spanning multiple rows
\usepackage{dcolumn}  %% align table columns on decimal point

\usepackage[colorlinks=true,linkcolor=blue,citecolor=blue]{hyperref} 

\usepackage[normalem]{ulem} %% provides underline command, \ul
\usepackage{soul} %% spacing out (letterspacing), underlining, striking out, etc.
\usepackage{amsthm}  %% AMS formatting of {theorem} environments
\usepackage{color,xcolor} %% foreground (text, rules, etc.) and background colour management
\usepackage{lipsum}

\usepackage{comment}

\usepackage{soul}

\begin{document}
\title{Origin and Signatures of the Josephson Diode Effect in van der Waals Josephson Junctions with Bilayer Interfacial Magnetization}

\date{\today}

\author{Cheong-Eung Ahn}
\altaffiliation{These authors contributed equally to this work.}
\affiliation{Department of Physics, Pohang University of Science and Technology, Pohang, 37673, Republic of Korea}

\author{Seung-Hyun Shin}
\altaffiliation{These authors contributed equally to this work.}
\affiliation{Department of Physics, Pohang University of Science and Technology, Pohang, 37673, Republic of Korea}

\author{Gil-Ho Lee}
\thanks{lghman@postech.ac.kr}
\affiliation{Department of Physics, Pohang University of Science and Technology, Pohang, 37673, Republic of Korea}
\affiliation{Center for Quantum Materials at Extreme Conditions, Institute for Basic Science, Pohang 37673, Korea}

\author{Gil Young Cho}
\thanks{gilyoungcho@kaist.ac.kr}
\affiliation{Department of Physics, Korea Advanced Institute of Science and Technology, Daejeon 34141, Republic of Korea}
\affiliation{Center for Artificial Low Dimensional Electronic Systems, Institute for Basic Science, Pohang 37673, Korea}

\begin{abstract}
Despite the competition between ferromagnetism and spin-singlet superconductivity, materials such as $\mathrm{Fe}\mathrm{Te}_{0.55}\mathrm{Se}_{0.45}$ have been suggested to support both bulk superconductivity and surface ferromagnetism. When such materials are used to form van der Waals Josephson junctions, bilayer interfacial magnetization may develop along the superconducting weak link. We adopt a generalized $\varphi_0$-junction formalism that accounts for bidirectional coupling between the interfacial magnetization and the Josephson current. Combining numerical simulations with analytical calculations, we show how this coupling gives rise to the Josephson diode effect and how an applied magnetic field can tune it. We discuss experimental signatures in terms of the critical current interference pattern, voltage steps in the microwave response, and features of dynamic magnetic resonance in the current-voltage characteristic as experimental evidence for the bidirectional coupling.
\end{abstract}

\maketitle

\section{Introduction}
The Josephson diode effect is a type of non-reciprocal transport in superconducting Josephson junctions in which critical supercurrents for positive and negative bias directions differ in magnitude. In recent years, various systems have been found to exhibit the Josephson diode effect, either in Josephson junctions, or intrinsically in a single superconductor, sometimes referred to as the superconducting diode effect~\cite{nadeem2023superconducting}. At zero voltage, the Josephson diode effect typically requires the simultaneous breaking of inversion and time-reversal symmetries~\cite{zhang2022general}, as can occur with finite-momentum Cooper pairing~\cite{scammell2022theory,davydova2022universal}. Other mechanisms such as broken inversion symmetry with voltage-dependent Rashba coupling or electric polarization~\cite{zhang2022general} have also been proposed.

The Josephson diode effect can be realized in superconductor-ferromagnet-superconductor (SFS) junctions. Specifically, the individual superconductors may be fully symmetric, but the symmetry of the Josephson junction is broken by a non-centrosymmetric ferromagnetic weak link, thus enabling non-reciprocal transport~\cite{wu2022field,narita2022field,jeon2022zero,trahms2023diode}.

Our work is motivated by recent experiments on $\mathrm{Fe}\mathrm{Te}_{1-x}\mathrm{Se}_{x}$ (FTS), primarily for $x\approx 0.45$, and on the corresponding van der Waals Josephson junctions, which have exhibited the Josephson diode effect~\cite{qiu2023emergent,li2024field,dong2026robust,zeng2025large,comp,liu2026nontrivial}. The simultaneous presence of superconductivity in the bulk and ferromagnetism on the surface is likely crucial to the mechanism of the Josephson diode effect in FTS junctions~\cite{zaki2021time,li2021electronic,mclaughlin2021strong,farhang2023revealing,lin2023direct,roppongi2025topology,xiang2026supercurrent,qiu2023emergent,liu2026nontrivial}. Surface ferromagnetism breaks time-reversal symmetry, and likely has a direct effect on the superconducting weak link. The van der Waals interface also naturally allows inversion symmetry to be broken by differences in effective chemical potential~\cite{shan2010effective,qiu2023emergent}, and by mechanical stresses and deformations~\cite{bernevig2005spin,li2016atomically,fukaya2018asymmetrically,dong2026robust}. Because spin-singlet Cooper pairing involves opposing spins, whereas ferromagnetism is characterized by spin alignment, the presence of both phases in a single sample is a non-trivial property of FTS. Additionally, FTS has been reported to host topological surface states and Majorana zero modes~\cite{wang2015topological,zhang2018observation,rameau2019interplay,lohani2020band,li2024orbital,massee2015imaging,yin2015observation,chen2018discrete,wang2018evidence,machida2019zero,chen2020atomic}.

In this paper, to model FTS-FTS van der Waals Josephson junctions, we consider a generalization of SFS $\varphi_0$-junctions~\cite{buzdin2008direct} in which we describe the interfacial magnetization as two \emph{anti}ferromagnetically-coupled ferromagnetic layers. First, we show that as a result of the feedback between interfacial magnetization and Josephson current, the static effective current-phase relation has a prominent second-harmonic which is phase shifted from the first-harmonic, leading to a Josephson diode effect. Second, we use Shapiro steps in the quasi-static and weak resonance limit to probe the quasi-static effective current-phase relation, providing an additional signature to the origins of the Josephson diode effect. Finally, we discuss signatures of magnetic resonance~\cite{konschelle2009magnetic} in the DC and AC current-voltage characteristics. This serves as direct evidence for the mutually coupled dynamics of interfacial magnetization and Josephson current. While various mechanisms exist in which interfacial magnetization can produce a Josephson diode effect, the combination of these three signatures in experiments~\cite{comp}, in particular, the experimental observation of magnetic resonance, strongly suggests bidirectional coupling as the primary mechanism of the Josephson diode effect.

This paper is organized as follows. In section II, we describe our model. In section III, we discuss the emergence of the Josephson diode effect, and the critical current interference pattern. In section IV, we discuss Shapiro steps. In section V, we discuss features of magnetic resonance in the DC and AC current-voltage characteristic.

\section{Model}
\subsection{Coupling of Josephson Current and Interfacial Magnetization}
In \cite{buzdin2008direct}, on the basis of both an effective Ginzburg-Landau theory and a semiclassical Eliashberg theory, a ferromagnetic weak link with Rashba spin-orbit coupling was shown to give a current-phase relation,
\begin{equation*}
I\left(\varphi,\mathbf{m}\right)=I_1\sin\left(\varphi-\bm{\alpha}\cdot\mathbf{m}\right),
\end{equation*}
where $\mathbf{m}=\mathbf{M}/M_S$ is the ferromagnetic reduced magnetization, $M_S=\norm{\mathbf{M}}$ is the saturation magnetization, $\bm{\alpha}$ is normal to both the Josephson current and inversion breaking, and the magnitude depends on a multitude of factors such as the coupling strength, inversion breaking magnitude, and junction geometry. One can also consider Dresselhaus spin-orbit coupling, which modifies the orientation of $\bm{\alpha}$.

For FTS Josephson junctions, as the superconductors develop ferromagnetic order on the surface, we consider a weak link with two ferromagnets, i.e. SFFS junctions. Generalizing the effective Ginzburg-Landau theory~\cite{buzdin2008direct}, we model the coupling between the Josephson current and the combined magnetization of both top and bottom surface ferromagnets as
\begin{equation}
\label{eq:CPR}
I\left(\varphi,\mathbf{m}_t,\mathbf{m}_b\right)\approx I_1\sin\left(\varphi-\bm{\alpha}\cdot\mathbf{m}_+\right)+I_2\sin 2\varphi,
\end{equation}
where $\mathbf{m}_+=\left(\mathbf{m}_t+\mathbf{m}_b\right)/2$ is the aligned magnetization of the top and bottom layers, and we have additionally incorporated a small intrinsic second harmonic contribution~\cite{golubov2004current}, similar to \cite{jeon2022zero}.

\subsection{Interfacial Magnetic Order}
Surface-magneto-optic-Kerr effect measurements suggest the surface magnetization of FTS exhibits magnetic-anisotropy-driven in-plane 2D ferromagnetism~\cite{farhang2023revealing}. In-plane ferromagnetism is further supported by scanning superconducting quantum interference device microscopy~\cite{xiang2026supercurrent}. As the crystal symmetries of FTS satisfy in-plane $C_4$ symmetry, the lowest-order choices is for the easy axes to be either along the crystalline axes, i.e., $x$- or $y$-axes, or to be aligned along the diagonal directions. We explicitly assume the former case, but note that the latter case gives qualitatively similar results.

When two FTS flakes are brought together to form a Josephson junction, the magnetization of the top and bottom layers can interact, and may order relative to one another. Indeed, magnetic hysteresis~\cite{qiu2023emergent,comp} and the magnetic resonant frequency obtained from current-voltage characteristics of the Josephson junction~\cite{comp} are consistent with anti-alignment of the top and bottom magnetizations. As such, the aligned magnetization of the top and bottom layers mostly cancel, and it is primarily through the coupling with external magnetic field or the Josephson current that an aligned magnetization is induced, which in turn affects the Josephson current, Eq.~\eqref{eq:CPR}, establishing a bidirectional coupling.

Taking into account the magnetic-anisotropy-driven 2D ferromagnetism of each layer, the antiferromagnetic exchange coupling between the top and bottom layers, the Zeeman coupling with external magnetic field, and the coupling with Josephson current, we write the magnetic energy density as
\begin{align}
\label{eq:magnetic-energy}
&\mathcal{E}\left(\varphi,\mathbf{m}_t,\mathbf{m}_b\right)\\
&=\sum_{\ell=t,b}\left(\frac{1}{2}K_1m_{\ell,z}^2+\frac{1}{2}K_2m_{\ell,x}^2m_{\ell,y}^2\right)\nonumber\\
&\quad+\frac{1}{2}J_\text{ex}\mathbf{m}_t\cdot\mathbf{m}_b-\frac{M_S\lambda_Z}{A}\sum_{\ell=t,b}\mathbf{m}_\ell\cdot\mathbf{B}^\text{eff}\nonumber\\
&\quad-\frac{\hbar}{2e}\frac{I_1}{A}\cos\left(\varphi-\bm{\alpha}\cdot\mathbf{m}_+\right),\nonumber
\end{align}
where $K_1,K_2>0$ are the magnetic anisotropies, $J_\text{ex}>0$ is the antiferromagnetic exchange coupling between the top and bottom layers, $\lambda_Z$ is the effective thickness of the top and bottom magnets for Zeeman coupling, and $A$ is the junction area. The last line denotes the coupling with Josephson current, Eq.~\eqref{eq:CPR}. Here we ignore spatial variations of the top and bottom layer magnetizations, assuming that in-plane ferromagnetic exchange coupling is at an energy scale exceeding relevance. Operationally, our experiments are conducted initialized at $T\sim 20\:\mathrm{mK}$~\cite{comp}, far lower than the magnetic transition critical temperature~\cite{mclaughlin2021strong,farhang2023revealing,roppongi2025topology,liu2026nontrivial,xiang2026supercurrent,qiu2023emergent}.

\subsection{Equations of Motion}
To study the dynamics of the Josephson current, we considered a generalized resistively capacitance shunted junction (RCSJ) model, using the interfacial-magnetization-unresolved current-phase relation, Eq.~\eqref{eq:CPR}, and a non-equilibrium contribution derived from an Eliashberg-Keldysh formalism~\cite{rabinovich19resistive,shukrinov2020resonance}. In dimensionless form, the RCSJ equations of motion are
\begin{align}
\beta_c\frac{\diff v}{\diff\left(\omega_Jt\right)}&=-v-\iota\left(\varphi,\mathbf{m}_+\right)+\bm{\alpha}\cdot\frac{\diff\mathbf{m}_+}{\diff(\omega_Jt)}+\iota_b(t),\label{eq:RCSJ-voltage}\\
\frac{\diff\varphi}{\diff\left(\omega_Jt\right)}&=v,\label{eq:RCSJ-phase}
\end{align}
where $v(t)=V(t)/(I_1R)$ is the normalized voltage, $\iota_b(t)=I_b(t)/I_1$ is the normalized net current, and $R$ is the effective shunt resistance of the Josephson junction. Additional parameters are defined later. Note that we have ignored spatial variations of the superconducting phase, and focus only on their \emph{lumped} time dynamics. The effects of spatial variations are reintroduced later.

\begin{widetext}
The Josephson current dynamics are coupled with the magnetization dynamics, described by the Landau-Lifshitz-Gilbert (LLG) equations of motion corresponding to Eq.~\eqref{eq:magnetic-energy},
\begin{align}
\frac{\diff\mathbf{m}_+}{\diff\left(\omega_Mt\right)}&=\frac{\eta}{1+\zeta_M^2}\begin{bmatrix}
+m_{+,y}m_{+,z}+m_{-,y}m_{-,z}\\
-m_{+,x}m_{+,z}-m_{-,x}m_{-,z}\\
0
\end{bmatrix}\label{eq:LLG-FM}\\
&\qquad+\frac{\eta\kappa}{1+\zeta_M^2}\begin{bmatrix}
-\left(m_{+,x}^2+m_{-,x}^2\right)\left(m_{+,y}m_{+,z}+m_{-,y}m_{-,z}\right)\\
+\left(m_{+,y}^2+m_{-,y}^2\right)\left(m_{+,x}m_{+,z}+m_{-,x}m_{-,z}\right)\\
\left(m_{+,x}^2+m_{-,x}^2-m_{+,y}^2-m_{-,y}^2\right)\left(m_{+,x}m_{+,y}+m_{-,x}m_{-,y}\right)
\end{bmatrix}\nonumber\\
&\qquad+\frac{2\eta\kappa}{1+\zeta_M^2}\begin{bmatrix}
-m_{+,x}m_{-,x}\left(m_{+,y}m_{-,z}+m_{-,y}m_{+,z}\right)\\
+m_{+,y}m_{-,y}\left(m_{+,x}m_{-,z}+m_{-,x}m_{+,z}\right)\\
\left(m_{+,x}m_{-,x}-m_{+,y}m_{-,y}\right)\left(m_{+,x}m_{-,y}+m_{-,x}m_{+,y}\right)
\end{bmatrix}\nonumber\\
&\qquad-\frac{\zeta_M}{1+\zeta_M^2}\left[\eta^{-1}-\eta\kappa-c_1\left(\mathbf{m}_+,\mathbf{m}_-\right)\right]\mathbf{m}_+-\frac{\zeta_M\eta}{1+\zeta_M^2}\begin{bmatrix}
0\\
0\\
m_{+,z}
\end{bmatrix}-\frac{\zeta_M\eta\kappa}{1+\zeta_M^2}\begin{bmatrix}
\left(m_{+,y}^2+m_{-,y}^2\right)m_{+,x}\\
\left(m_{+,x}^2+m_{-,x}^2\right)m_{+,y}\\
0
\end{bmatrix}\nonumber\\
&\qquad+\frac{\zeta_M}{1+\zeta_M^2}c_2\left(\mathbf{m}_+,\mathbf{m}_-\right)\mathbf{m}_--\frac{2\zeta_M\eta\kappa}{1+\zeta_M^2}\begin{bmatrix}
m_{+,y}m_{-,y}m_{-,x}\\
m_{+,x}m_{-,x}m_{-,y}\\
0
\end{bmatrix}\nonumber\\
&\qquad-\frac{1}{1+\zeta_M^2}\mathbf{m}_+\times\mathbf{h}\left(\varphi,\mathbf{m}_+\right)+\frac{\zeta_M}{1+\zeta_M^2}\left[\mathbf{h}\left(\varphi,\mathbf{m}_+\right)-\left(\mathbf{m}_+\cdot\mathbf{h}\left(\varphi,\mathbf{m}_+\right)\right)\mathbf{m}_+-\left(\mathbf{m}_-\cdot\mathbf{h}\left(\varphi,\mathbf{m}_+\right)\right)\mathbf{m}_-\right],\nonumber\\
\frac{\diff\mathbf{m}_-}{\diff\left(\omega_Mt\right)}&=\frac{\eta^{-1}-\eta\kappa}{1+\zeta_M^2}\left(\mathbf{m}_-\times\mathbf{m}_+\right)+\frac{\eta}{1+\zeta_M^2}\begin{bmatrix}
+m_{+,y}m_{-,z}+m_{-,y}m_{+,z}\\
-m_{+,x}m_{-,z}-m_{-,x}m_{+,z}\\
0
\end{bmatrix}\label{eq:LLG-AFM}\\
&\qquad+\frac{\eta\kappa}{1+\zeta_M^2}\begin{bmatrix}
-\left(m_{+,x}^2+m_{-,x}^2\right)\left(m_{+,y}m_{-,z}+m_{-,y}m_{+,z}\right)\\
+\left(m_{+,y}^2+m_{-,y}^2\right)\left(m_{+,x}m_{-,z}+m_{-,x}m_{+,z}\right)\\
\left(m_{+,x}^2+m_{-,x}^2-m_{+,y}^2-m_{-,y}^2\right)\left(m_{+,x}m_{-,y}+m_{-,x}m_{+,y}\right)
\end{bmatrix}\nonumber\\
&\qquad+\frac{2\eta\kappa}{1+\zeta_M^2}\begin{bmatrix}
-m_{+,x}m_{-,x}\left(m_{+,y}m_{+,z}+m_{-,y}m_{-,z}\right)\\
+m_{+,y}m_{-,y}\left(m_{+,x}m_{+,z}+m_{-,x}m_{-,z}\right)\\
\left(m_{+,x}m_{-,x}-m_{+,y}m_{-,y}\right)\left(m_{+,x}m_{+,y}+m_{-,x}m_{-,y}\right)
\end{bmatrix}\nonumber\\
&\qquad+\frac{\zeta_M}{1+\zeta_M^2}c_1\left(\mathbf{m}_+,\mathbf{m}_-\right)\mathbf{m}_--\frac{\zeta_M\eta}{1+\zeta_M^2}\begin{bmatrix}
0\\
0\\
m_{-,z}
\end{bmatrix}-\frac{\zeta_M\eta\kappa}{1+\zeta_M^2}\begin{bmatrix}
\left(m_{+,y}^2+m_{-,y}^2\right)m_{-,x}\\
\left(m_{+,x}^2+m_{-,x}^2\right)m_{-,y}\\
0
\end{bmatrix}\nonumber\\
&\qquad+\frac{\zeta_M}{1+\zeta_M^2}c_2\left(\mathbf{m}_+,\mathbf{m}_-\right)\mathbf{m}_+-\frac{2\zeta_M\eta\kappa}{1+\zeta_M^2}\begin{bmatrix}
m_{+,y}m_{-,y}m_{+,x}\\
m_{+,x}m_{-,x}m_{+,y}\\
0
\end{bmatrix}\nonumber\\
&\qquad-\frac{1}{1+\zeta_M^2}\mathbf{m}_-\times\mathbf{h}\left(\varphi,\mathbf{m}_+\right)-\frac{\zeta_M}{1+\zeta_M^2}\left[\left(\mathbf{m}_-\cdot\mathbf{h}\left(\varphi,\mathbf{m}_+\right)\right)\mathbf{m}_++\left(\mathbf{m}_+\cdot\mathbf{h}\left(\varphi,\mathbf{m}_+\right)\right)\mathbf{m}_-\right],\nonumber
\end{align}
where $\mathbf{m}_-=\left(\mathbf{m}_t-\mathbf{m}_b\right)/2$ is the anti-aligned magnetization of the top and bottom layers. The anisotropy of magnetization dynamics introduces dimensionless parameters,
\begin{equation*}
\eta=\sqrt{\frac{K_1}{J_\text{ex}+K_2}},\qquad\kappa=\frac{K_2}{K_1}.
\end{equation*}
\end{widetext}

In our system, we have two timescales, given by the Josephson and magnetic characteristic frequencies,
\begin{equation*}
\omega_J=\frac{2e}{\hbar}I_1R,\qquad\omega_M=\frac{\gamma}{\mu_0M_S}\sqrt{\left(J_\text{ex}+K_2\right)K_1}.
\end{equation*}
The dissipation of Josephson current dynamics is characterized by the Stewart-McCumber parameter $\beta_c=\omega_J(RC)$, where $C$ is the effective capacitance of the Josephson junction, while the dissipation of magnetization dynamics is primarily characterized by the Gilbert damping factor $\zeta_M$, with higher-order dissipation coefficients,
\begin{align*}
c_1(\mathbf{m}_+,\mathbf{m}_-)&=\left(\eta^{-1}-\eta\kappa\right)\norm{\mathbf{m}_+}^2+\eta\left(m_{+,z}^2+m_{-,z}^2\right)\\
&\quad+2\eta\kappa\left(m_{+,x}^2+m_{-,x}^2\right)\left(m_{+,y}^2+m_{-,y}^2\right)\\
&\quad+8\eta\kappa m_{+,x}m_{-,x}m_{+,y}m_{-,y},\\
c_2(\mathbf{m}_+,\mathbf{m}_-)&=2\eta m_{+,z}m_{-,z}\\
&\quad+4\eta\kappa\left(m_{+,x}^2+m_{-,x}^2\right)m_{+,y}m_{-,y}\\
&\quad+4\eta\kappa m_{+,x}m_{-,x}\left(m_{+,y}^2+m_{-,y}^2\right).
\end{align*}
These terms make up a damped coupled oscillator with six degrees of freedom.

The feedback between magnetization dynamics and Josephson current is mediated through the normalized current-phase relation, $\iota\left(\varphi,\mathbf{m}_+\right)=I\left(\varphi,\mathbf{m}_+\right)/I_1$, and the normalized effective field for the Zeeman and Josephson current coupling,
\begin{equation}
\label{eq:field}
\mathbf{h}\left(\varphi,\mathbf{m}_+\right)=\frac{\mathbf{B}^\text{ext}}{B^M}+\bm{\alpha}\Gamma\sin\left(\varphi-\bm{\alpha}\cdot\mathbf{m}_+\right),
\end{equation}
where
\begin{equation*}
\frac{1}{B^M}=\frac{M_S\lambda_Z/A}{\sqrt{\left(J_\text{ex}+K_2\right)K_1}},\qquad\Gamma=\frac{\left(\hbar/2e\right)\left(I_1/A\right)}{2\sqrt{\left(J_\text{ex}+K_2\right)K_1}}.
\end{equation*}

The equations of motion were simultaed using a third-order strong stability preserving Runge-Kutta method. See Appendix \ref{org:appendix:add-details} for additional details and parameters.

\subsection{Spatial Variations of Superconducting Phase and Magnetic Domains}
The superconducting phase naturally exhibits spatial variations in the presence of magnetic fields, which consists of both external magnetic fields that are applied to the Josephson junction, and the magnetic field from the interfacial magnetization. As a simplification, we assume a dominance of the interlayer ferromagnetic exchange coupling over the coupling with Josephson current, thus ignoring spatial variations of interfacial magnetization even in the presence of spatial variations of superconducting phase.

Additionally, in polar Kerr measurements, reproducibility across different spatial locations on the same flake indicate uniform magnetic ordering across flakes of $\sim 5\:\mu\mathrm{m}$~\cite{liu2026nontrivial}, similar to the size used in our companion paper~\cite{comp}. As such, we assume magnetic monodomains. Across the junction, we will then regions of mostly antiferromagnetically $x$-axis aligned magnetization and $y$-axis aligned magnetization, i.e. easy $x$- and $y$-axis magnetic domain. For our purposes, we have taken the incoherent average of easy $x$- and $y$-axis magnetic domains, but our results remain qualitatively the same if only one is chosen.

The spatial variations of superconducting phase are incorporated by generalizing Eq.~\eqref{eq:RCSJ-phase} of the RCSJ-LLG equations to a partial differential equation,
\begin{equation}
\frac{\partial\varphi}{\partial\left(\omega_Jt\right)}=v,\qquad\nabla_\parallel\varphi=\frac{2\pi}{\Phi_0}d_\text{eff}\left(\hat{\mathbf{z}}\times\mathbf{B}_\parallel\right),
\label{eq:RCSJ-phase-extended}
\end{equation}
where $d_\text{eff}$ is the effective thickness of the junction, including the penetration of the magnetic field. We also must now view Eq.~\eqref{eq:CPR} and \eqref{eq:field} as giving the \emph{local} Josephson current and effective field, and replace their placement in the RCSJ-LLG equations with the total Josephson current and effective field,
\begin{align*}
\overline{I}\left(\varphi(\mathbf{r}),\mathbf{m}_+\right)&\approx\frac{I_1}{A}\int_{\mathcal{A}}\diff^2\mathbf{r}\:\sin\left[\varphi(\mathbf{r})-\bm{\alpha}\cdot\mathbf{m}_+\right]\nonumber\\
&\qquad+\frac{I_2}{A}\int_{\mathcal{A}}\diff^2\mathbf{r}\:\sin 2\varphi\left(\mathbf{r}\right),
\end{align*}
and
\begin{align*}
\overline{\mathbf{h}}\left(\varphi(\mathbf{r}),\mathbf{m}_+\right)=\frac{\mathbf{B}^\text{ext}}{B^M}+\frac{\bm{\alpha}\Gamma}{A}\int_{\mathcal{A}}\diff^2\mathbf{r}\:\sin\left[\varphi(\mathbf{r})-\bm{\alpha}\cdot\mathbf{m}_+\right].
\end{align*}

Ignoring the additional interference effects from aligned interfacial magnetization, the spatial part of Eq.~\eqref{eq:RCSJ-phase-extended} can be solved as
\begin{equation*}
\varphi\left(\mathbf{r}\right)=\overline{\varphi}+\frac{2\pi}{\Phi_0}d_\text{eff}\left[\mathbf{r}\cdot\left(\hat{\mathbf{z}}\times\mathbf{B}^\text{ext}\right)\right],
\end{equation*}
where $\overline{\varphi}=\varphi\left(\mathbf{r}=0\right)$ is again a number, simplifying the RCSJ-LLG equations back from a partial differential equation to an ordinary differential equation with integrated expressions for the expressions for integrated Josephson current and effective field,
\begin{align*}
\overline{I}\left(\overline{\varphi},\mathbf{m}_+\right)&\approx\overline{I}_1\sin\left(\overline{\varphi}-\bm{\alpha}\cdot\mathbf{m}_+\right)+\overline{I}_2\sin 2\overline{\varphi},\\
\overline{\mathbf{h}}\left(\overline{\varphi},\mathbf{m}_+\right)&\approx\frac{\mathbf{B}^\text{as}+\mathbf{B}^\text{ext}}{B^M}+\bm{\alpha}\overline{\Gamma}\sin\left(\overline{\varphi}-\bm{\alpha}\cdot\mathbf{m}_+\right).
\end{align*}
Here a rest magnetic field $\mathbf{B}^\text{as}$ is incorporated as macroscopic asymmetry of the Josephson junction device~\cite{comp} can lead to improper cancellation of the top and bottom magnetizations even at rest, providing a shift of the effective magnetic field.

Further approximating the junction as an $xy$-aligned rectangle, for external magnetic fields aligned to the $x$($y$)-axis, we have the interference rescaled parameters,
\begin{gather}
\overline{I}_1=I_1\frac{\sin\left(\pi\Phi^\text{ext}/\Phi_0\right)}{\pi\Phi^\text{ext}/\Phi_0},\quad\overline{\Gamma}=\Gamma\frac{\sin\left(\pi\Phi^\text{ext}/\Phi_0\right)}{\pi\Phi^\text{ext}/\Phi_0},\label{eq:interference-rescaling_simple}\\
\overline{I}_2=I_2\frac{\sin\left(2\pi\Phi^\text{ext}/\Phi_0\right)}{2\pi\Phi^\text{ext}/\Phi_0},\nonumber
\end{gather}
where $\Phi_0$ is the flux quanta,
\begin{equation*}
\Phi^\text{ext}=\begin{cases}
B_x^\text{ext}L_yd_\text{eff} & \text{$x$-aligned magnetic field}\\
B_y^\text{ext}L_xd_\text{eff} & \text{$y$-aligned magnetic field}
\end{cases},
\end{equation*}
and $L_y$ ($L_x$) is the $y$($x$)-direction horizontal length of the junction. This interference-rescaling of the parameters results in characteristic Fraunhofer patterns.

\section{Josephson Diode Effect}

\begin{figure}[b!]
\centering
\includegraphics{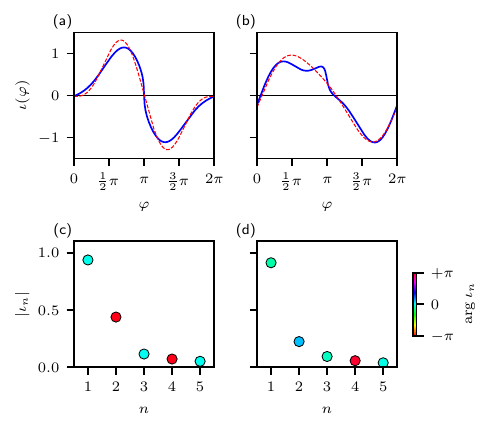}
\caption{\textbf{Static magnetization-resolved effective current-phase relations.} Eq.~\eqref{eq:effective-CPR} at (a) free-field and (b) near the first-harmonic Fraunhofer node. Blue lines are the numerical simulation, and red dashed lines are the first-order approximation. (c,d) Complex Fourier components of (a,b), respectively.}
\label{fig:M1_EffectiveCPR}
\end{figure}

For each superconducting phase difference $\varphi$, there is a magnetization configuration which minimizes the magnetic energy, Eq.~\eqref{eq:magnetic-energy}, which can be substituted into Eq.~\eqref{eq:CPR} to give an effective magnetization-resolved current-phase relation,
\begin{equation}
\label{eq:effective-CPR}
I^\text{eff}\left(\varphi\right)=I_1\sin\left[\varphi-\bm{\alpha}\cdot\mathbf{m}_+^\text{eq}(\varphi)\right]+I_2\sin 2\varphi.
\end{equation}
For magnetic monodomains, we can evaluate the effective current-phase relation up to first-order as
\begin{equation*}
I^\text{eff}\left(\varphi\right)=I_1\sin\left(\varphi-\varphi_0^\text{eff}\right)+I_{2}^{\text{eff}}\sin 2\varphi+\mathcal{O}\left(h^2\right),
\end{equation*}
where $I_{2}^{\text{eff}}$ is the effective second harmonic,
\begin{equation*}
I_{2}^{\text{eff}}=I_2-\frac{1}{2}I_1\eta\Gamma\begin{cases}
\alpha_y^2 & \text{easy $x$-axis}\\
\alpha_x^2 & \text{easy $y$-axis}
\end{cases},
\end{equation*}
and $\varphi_0^\text{eff}$ is the effective phase shift in the first harmonic,
\begin{equation*}
\varphi_0^\text{eff}=\frac{\eta}{B^M}\begin{cases}
\alpha_y\left(B_{y}^\text{as}+B_y^\text{ext}\right) & \text{easy $x$-axis}\\
\alpha_x\left(B_{x}^\text{as}+B_x^\text{ext}\right) & \text{easy $y$-axis}
\end{cases}.
\end{equation*}
The derivation is in Appendix \ref{org:appendix:JDE}. Compared with numerical results~[Fig.~\ref{fig:M1_EffectiveCPR}], we observe that while some overall features are captured by Eq.~\eqref{eq:effective-CPR}, there are additional phase shifts and the strong presence of higher harmonics.

\begin{figure}[t!]
\centering
\includegraphics{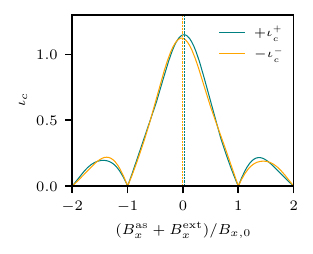}
\caption{\textbf{Critical current interference pattern.} Numerically simulated critical current interference patterns as a function of external magnetic field. Dashed lines indicate the peak positions, which are split from zero field.}
\label{fig:M2_CriticalCurrent}
\end{figure}

With both a second harmonic and an effective phase shift in the first harmonic, this current-phase relation exhibits the Josephson diode effect enabled by the coupling with interfacial magnetization. Indeed our numerical simulations of the critical current exhibits a Josephson diode effect~[Fig.~\ref{fig:M2_CriticalCurrent}]. Additionally, we note that feedback of the interfacial magnetization negatively enhances the effective second harmonic amplitude, as seen by comparing [Fig.~\ref{fig:M1_EffectiveCPR}(c,d)] with the intrinsic second harmonic values listed in [Table~\ref{tab:parameters}]. This non-trivially affects the critical current interference patterns to not be captured by a singular current-phase relation.

\section{Quasi-Static Shapiro Steps}

\begin{figure*}
\centering
\includegraphics{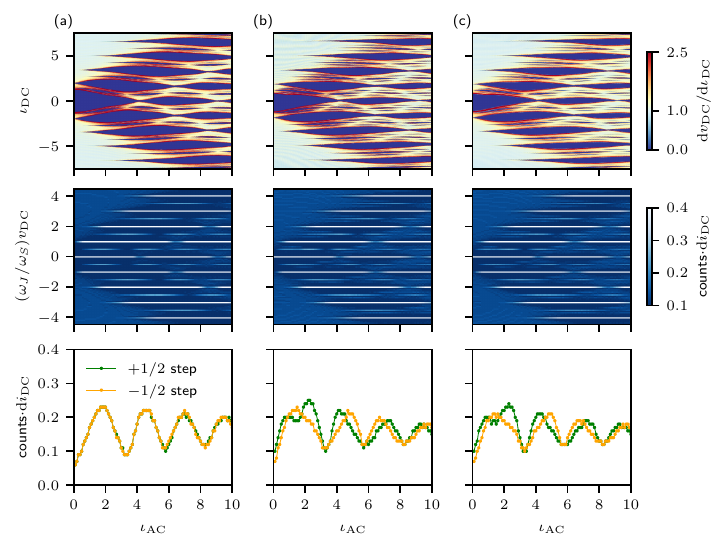}
\caption{\textbf{Shapiro steps.} (a) RSJ-only simulation of the intrinsic CPR. (b) Full RSJ-LLG simulation. (c) Full RSJ-LLG simulation with thermal noise, averaged over 12 realizations. For (a-c), the first row shows the normalized differential resistance. The second row plots a bincount map of the voltages, visualizing the Shapiro steps. The third row are line cuts of the second row figures, focusing on the $\pm 1/2$ Shapiro steps.}
\label{fig:M3_ShapiroSteps}
\end{figure*}

Shapiro step measurements can act as a sensitive probe of higher-harmonic and phase-shifted CPR components in current-phase relations~\cite{kleiner1996pair,goldobin2007josephson,volkov2024josephson,tsarev2025all}. However, they can also be complicated to interpret by non-dissipative dynamics and noise~\cite{kautz1996noise}, the resonance dynamics of Josephson current and interfacial magnetization, and the non-equilibrium contribution to Josephson current~\cite{rabinovich19resistive}, which are not reflective of the static relations which govern the Josephson diode effect, which constitute the main focus of our study. As such, we choose to focus on the overdamped limit ($\beta_c\rightarrow 0$), and the fast magnetization dynamics limit ($\omega_M\gg\omega_S,\omega_J$), which allow us to apply Eq.~\eqref{eq:effective-CPR} quasi-statically. Practically, this limit can be accessed by applying an external magnetic field so $\Phi^\text{tot}\approx\Phi_0$~\cite{comp}. As discussed in Appendix \ref{org:appendix:SS}, due to the non-equilibrium contribution to the RCSJ dynamics, the effective magnetization-resolved current-phase relation registered by the Shapiro step measurements slightly differs from Eq.~\eqref{eq:effective-CPR}, but has the same first-order effective phase shift, and thus remains reflective of the origins of the Josephson diode effect.

To check this interpretation of the role of interfacial magnetization, we compare RSJ-LLG simulations with RSJ-only simulations of the intrinsic current-phase relation, $I(\varphi)=I_1\sin\varphi+I_2\sin 2\varphi$~[Fig.~\ref{fig:M3_ShapiroSteps}(a,b)]. We observe that the half-integer Shapiro steps are enhanced and asymmetric for the RSJ-LLG simulation relative to the intrinsic current-phase relation. This confirms our interpretation of the role of interfacial magnetization in producing the Josephson diode effect.

We also note the observation of larger denominator Shapiro steps ($\ev{V}=\frac{q}{p}\frac{\hbar\omega_S}{2e}$ with $p\geq 3$). The presence of large denominator fractional Shapiro steps were similarly noted in the SFS magnetic monodomain $\varphi_0$-junction system~\cite{nashaat2018devil}. While larger denominator Shapiro steps do naturally appear even with only the first and second harmonic present in the current-phase relation from higher order perturbations~\cite{tsarev2025all}, the abundance of larger denominator Shapiro steps may be closer attributed to the higher harmonics of the non-equilibrium effective current-phase relation. We note that the inclusion of realistic thermal noise smooths out the higher fractional Shapiro steps~[Fig.~\ref{fig:M3_ShapiroSteps}(c)], possibly explaining their apparent absence in experiments~\cite{comp}. The realization of thermal noise is discussed in Appendix \ref{org:appendix:add-details}.

\section{Magnetic Resonance}
In addition to the Josephson diode effect, the DC and AC current-voltage characteristic exhibit signatures of magnetic resonance, further establishing the coupled dynamics of magnetization and Josephson current.

First, we consider the DC current-voltage characteristic. Beyond $I_{c,\pm}$, the superconducting phase evolves as a time-dependent function, and gives a \textit{dynamic} effective magnetization-resolved current-phase relation,
\begin{align*}
I^\text{eff}\left[\varphi(t)\right]&=I_0^\text{eff}+I_1^\text{eff}\sin\left(\varphi(t)-\varphi_1^\text{eff}\right)\\
&\quad+I_2^\text{eff}\sin\left(\varphi(t)-\varphi_2^\text{eff}\right)+\cdots,
\end{align*}
where additional terms such as $I_0^\text{eff}$ are dynamically generated. The DC current-voltage characteristic captures the behavior of $I_0^\text{eff}$. Specifically, in the underdamped limit ($\beta_c\rightarrow\infty$), the DC current-voltage characteristic is given by
\begin{align*}
I_b&=\frac{V_\text{DC}}{R}-I_1\frac{\eta}{B^M}\begin{Bmatrix}
\alpha_yB_y^\text{ext}\\
\alpha_xB_x^\text{ext}
\end{Bmatrix}\\
&\quad+\frac{1}{2}I_1\eta\begin{Bmatrix}
\alpha_y^2\\
\alpha_x^2
\end{Bmatrix}\Gamma\frac{1}{\sigma}\frac{\frac{1}{1+\eta^2}\left(\frac{V_\text{DC}}{V_\text{MR}}\right)+\frac{\eta^2}{1+\eta^2}\left(\frac{V_\text{DC}}{V_\text{MR}}\right)^{-1}}{1+\frac{1}{\sigma^2}\left[\left(\frac{V_\text{DC}}{V_\text{MR}}\right)^{-1}-\left(\frac{V_\text{DC}}{V_\text{MR}}\right)\right]^2}\\
&\quad+\mathcal{O}(\beta_c^{-1})+\mathcal{O}(h^2),
\end{align*}
where
\begin{equation*}
V_\text{MR}=\frac{1}{\sqrt{1+\zeta_M^2}}\frac{\hbar\omega_M}{2e},\qquad\sigma=\frac{\zeta_M}{\sqrt{1+\zeta_M^2}}\left(\eta^{-1}+\eta\right),
\end{equation*}
are the approximate magnetic resonance voltage and normalized resonance peak width. The derivation is in Appendix \ref{org:appendix:MR}. The anomalous behavior of the DC current-voltage characteristic beyond the critical current can be identified with magnetic resonance, and occurs peaked at $V_\text{DC}\approx V_\text{MR}$.

\begin{figure}[t!]
\centering
\includegraphics{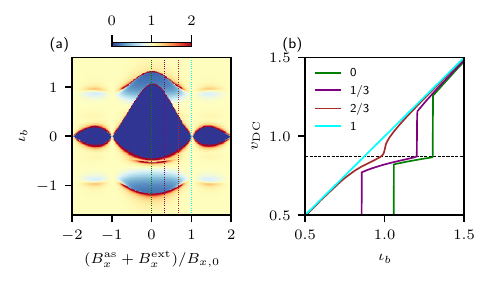}
\caption{\textbf{Magnetic resonance in the DC current-voltage characteristic.} (a) Differential resistance ($\diff v_\text{DC}/\diff\iota_b$) as a function of magnetic flux and DC bias current. (b) Current-voltage characteristic for $(B_x^\text{as}+B_x^\text{ext})/B_0=0,\frac{1}{3},\frac{2}{3},1$. In (a), these are delineated by corresponding colored dashed lines. Magnetic resonance features are observed peaked at $v_\text{DC}\approx v_\text{MR}$ (black dashed line).}
\label{fig:M4_MagneticResonance_DC}
\end{figure}

Although both magnetic and Fiske resonances exhibit magnetic-field-dependent interference patterns, their dependence on magnetic flux can be qualitatively different. In particular, the amplitude of the magnetic resonance oscillates in phase with the first-harmonic Fraunhofer pattern~[Fig.~\ref{fig:M4_MagneticResonance_DC}(a)], whereas that of the fundamental Fiske resonance exhibits a complementary field dependence, being suppressed at zero flux and remaining finite at the first Fraunhofer node~\cite{coon1965josephson,yabuki2016supercurrent,ai2021van}. Our theoretical analysis shows that the magnetic flux dependence is predominantly given by $\sim I_1\Gamma$, which interferes according to Eq.~\eqref{eq:interference-rescaling_simple}, resulting in the first-harmonic-Fraunhofer-like pattern. We also note that the differential conductance exhibits a crossover from continuous anomalies in the current-voltage characteristic to voltage jumps at strong magnetic resonance~[Fig.~\ref{fig:M4_MagneticResonance_DC}(b)], which can be attributed to hysteresis loops in the current-voltage characteristic.

\begin{figure}[t!]
\centering
\includegraphics{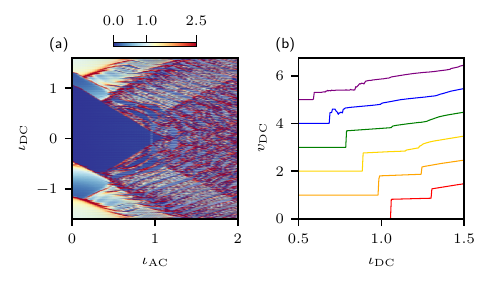}
\caption{\textbf{Magnetic resonance with AC current.} (a) Differential DC resistance ($\diff v_\text{DC}/\diff\iota_\text{DC}$) as a function of AC and DC bias current at free field. (b) DC current-voltage characteristic for $\iota_\text{AC}=0.0,0.1,\cdots,0.5$ (red, orange, gold, green, blue, purple, respectively; spaced by $\Delta v_\text{DC}=1$), near magnetic resonance.}
\label{fig:M5_MagneticResonance_AC}
\end{figure}

We now extend the DC current-voltage characteristic by adding an AC current drive. Specifically, we consider smaller external magnetic field and set $\omega_J\approx\omega_M$, while $\omega_S\ll\omega_J,\omega_M$. In addition to the Shapiro steps, we note the presence of voltage steps emerging from magnetic resonance~[Fig.~\ref{fig:M5_MagneticResonance_AC}(a,b)]. While quantized, these correspond to locked large amplitude magnetic oscillations~[Fig.~\ref{fig:M5_MagneticResonance_AC}(c,d)], not the quasi-static approximate ones, and are located at AC currents before the later onset of regular Shapiro steps.

\section{Discussion}
In this paper, we have discussed SFFS Josephson junctions with antiferromagnetic exchange coupling between the two ferromagnets, with particular emphasis on FTS van der Waals junctions. The system is well described by a generalized $\varphi_0$-junction formalism, with a bidirectional coupling between the interfacial magnetization and Josephson current. We show that this system exhibits the Josephson diode effect and magnetic resonance, which together serve as distinct signatures pointing to the magnetic origin of the Josephson diode effect. Specifically, one can probe the Josephson diode effect in detail by examining how the critical current interference pattern varies with the external magnetic field and by analyzing the quasi-static Shapiro steps, and magnetic resonance from the current-voltage characteristic. All these signatures were observed in the experiments reported in our companion paper~\cite{comp}, allowing us to attribute the Josephson diode effect to the bidirectional coupling between the interfacial magnetization and Josephson current.

Our proposed anti-ferromagnetic exchange coupling across the van der Waals interface may help resolve outstanding questions about the nature of superconductivity and ferromagnetism in FTS. Both the presence of a field-free Josephson diode effect, and the value of the magnetic resonance frequency~\cite{comp} are consistent with antiferromagnetic coupling between the two ferromagnets along the van der Waals interface, rather than a ferromagnetic, paramagnetic, or intrinsically antiferromagnetic weak link. The signatures we discuss are also generic to other SFFS junctions with anti-ferromagnetic exchange coupling, and may be applicable to other materials with coexisting superconductivity and surface ferromagnetism.

% based on a rough search (LLM aided), superconductivity + surface ferromagnetism seems to be currently unique to FTS. The only other case is Sr2RuO4, but the nature of surface ferromagnetism is said to be a 'loop current order', rather than conventional ferromagnetism. There are materials with superconductivity + bulk ferromagnetism, but our work is likely inapplicable here.

In our work, we have ignored additional interference effects from the aligned interfacial magnetization and screening due to the dynamics of $m_{z,\pm}$, assuming that the use of different parameters effectively incorporates both into our approximate model through different parameters. A full solution of Eq.~\eqref{eq:RCSJ-phase-extended} using magnetostatic and electrodynamic PDE solvers may provide a more detailed picture of the phenomenology of FTS Josephson junctions. Another question concerns the role of magnetic domains, which were ignored in our work. Because of the $C_4$ symmetry of FTS, there are two possible choices for the directions along which ferromagntisms align, naturally leading to separate magnetic domains. Experimental parameters such as junction geometry, temperature, and the application of anisotropic pressure may be used to assess the possible impact of magnetic domains. Finally, we note the presence of edge current channels~\cite{gray2019evidence,liu2026nontrivial}, which must also be considered together with variations in junction geometry.

\section*{Acknowledgments}
C.~E.~A., and G.~Y.~C., acknowledge the financial supports by Samsung Science and Technology Foundation under Project Number SSTF-BA2401-03, the NRF of Korea (Grants No. RS-2026-25479545, RS-2024-00410027, RS-2026-25467936, RS-2024-00444725, RS-2023-00256050, RS-2025-25453111, RS-2025-08542968) funded by the Korean Government (MSIT), the Air Force Office of Scientific Research under Award No. FA23862514026, and Institute for Basic Science under project code IBS-R014-D1. G.-H.L. and S.-H.S. acknowledge support from the Institute for Basic Science (IBS-R043-D1) and MSIT through the NRF (RS-2026-25585727) and the IITP-administered ITRC program (IITP-2026-RS-2022-00164799).

\appendix

\renewcommand{\theequation}{A\arabic{equation}}
\section{Additional Details of the Model\label{org:appendix:add-details}}
\subsection{Numerical Simulation of Equations of Motion}
We made use of the third-order strong stability preserving Runge-Kutta method,
\begin{equation*}
\vec{x}_{n+1}=\vec{x}_n+\left(\frac{1}{6}\vec{v}_n^{(1)}+\frac{1}{6}\vec{v}_n^{(2)}+\frac{2}{3}\vec{v}_n^{(3)}\right)\Delta t,
\end{equation*}
where $\vec{x}=\left(v,\varphi,\mathbf{m}_+,\mathbf{m}_-\right)$ or similar, and
\begin{align*}
\vec{v}_n^{(1)}&=\dot{\vec{x}}\left(t_n,\vec{x}_n,\iota_{T,n}\right),\\
\vec{v}_n^{(2)}&=\dot{\vec{x}}\left(t_n+\Delta t,\vec{x}_n+\vec{v}_n^{(1)}\Delta t,\iota_{T,n}\right),\\
\vec{v}_n^{(3)}&=\dot{\vec{x}}\left(t_n+\frac{1}{2}\Delta t,\vec{x}_n+\frac{1}{4}\vec{v}_n^{(1)}\Delta t+\frac{1}{4}\vec{v}_n^{(2)}\Delta t,\iota_{T,n}\right),
\end{align*}
while strictly enforcing the constraints $\norm{\mathbf{m}_t}=\norm{\mathbf{m}_b}=1$ at each time step.

\subsection{Parameters}

\begin{table}[t!]
\centering
\begin{tabular}{c|ccccc}
Figures & $I_2/I_1$ & $\omega_M/\omega_J$ & $\omega_S/\omega_J$ & $\beta_c$ & $\Gamma$\\\hline
[Fig.~\ref{fig:M1_EffectiveCPR}(a), \ref{fig:M2_CriticalCurrent}] & $-0.2$ & & & & $5\times 10^{-3}$\\\hline
[Fig.~\ref{fig:M1_EffectiveCPR}(b), \ref{fig:M3_ShapiroSteps}, \ref{fig:M6_EffectiveNeqCPR}] & $0.4$ & $22.6$ & $1.6$ & $0$ & $4\times 10^{-3}$\\\hline
[Fig.~\ref{fig:M4_MagneticResonance_DC}, \ref{fig:M5_MagneticResonance_AC}] & $-0.1$ & $0.87$ & $0.10$ & $7.5$ & $2\times 10^{-3}$\\
\end{tabular}
\caption{Additional parameters which are distinct for each figure. Unused parameters are not listed.}
\label{tab:parameters}
\end{table}

The parameters we have used are
\begin{gather*}
\eta=1,\quad\kappa=0.1,\quad\zeta_M=8\times 10^{-2},\\
\frac{\mathbf{B}^\text{as}}{B^M}=\frac{8\hat{\mathbf{x}}+0\hat{\mathbf{y}}}{1000},\quad\frac{B_{x,0}}{B^M}=\frac{75}{1000},\\
\bm{\alpha}=7\hat{\mathbf{x}}+14\hat{\mathbf{y}},
\end{gather*}
and for parameters which are distinct for each figure, these are listed in Table.~\ref{tab:parameters}.

Let us briefly comment on why the parameters are different for some figures, and how they are grouped. We use a distinct set of parameters between (quasi-)static effects and dynamic effects. This is to phenomenologically account for demagnetization effects, additional damping channels and non-Gilbert damping, notably the Meissner effect from $m_{z,\pm}$ dynamics. We also note that while we make use of the simple interference rescaling, Eq.~\eqref{eq:interference-rescaling_simple}, for plots over magnetic field, we use a distinct set of parameters in the vicinity of the first Fraunhofer node, i.e. the quasi-static Shapiro steps. This is to phenomenologically account for additional interference effects from the interfacial magnetization, and possible edge currents.

\subsection{Direct Coupling Between Magnetization and the Magnetic Component of RF Drive}
We note that coupling with the RF drive is only incorporated in the current and not assumed to directly couple with the interfacial magnetization through the magnetic component of interfacial magnetization. The normalized magnetic field strength in our experiments~\cite{comp} is estimated as $h_R\approx 3.1\times 10^{-4}\ll 1$, which is not enough to directly affect the Shapiro steps~\cite{shukrinov2024buzdin,nashaat2024buzdin}.

\subsection{Thermal Noise}
Thermal noise was incorporated by adding a thermal noise current $\iota_T(t)$, modeled with Johnson-Nyquist white noise,
\begin{equation*}
\ev{\iota_T(t)}=0,\quad\ev{\iota_T(t)\iota_T(t')}=\frac{2k_BT}{\Phi_0I_1}\frac{2\pi\delta\left(t-t'\right)}{\omega_J},
\end{equation*}
to the net bias current. Thermal noise was only added to the Shapiro step simulations where its' effects are most noticeable.

In our experimental companion paper~\cite{comp}, the experiments were performed initialized at $T\sim 20\:\mathrm{mK}$, corresponding to a normalized noise current scale,
\begin{equation*}
\sqrt{\frac{2k_BT}{\Phi_0\overline{I}_1}}\sim 0.012.
\end{equation*}
In our simulations, this value was raised by a factor of $2$ to further account for mid-experiment heating and other noise sources.

Although our simulations incorporate thermal noise, rather than make use of intrinsically stochastic Runge-Kutta methods, we used a single random sample per time step throughout the substeps of a non-stochastic Runge-Kutta method. Together with the strict enforcement of interfacial magnetization normalization, this creates a bottleneck on performance scaling with respect to time step size.

Practically, for each time step, the thermal noise current was sampled as
\begin{equation*}
\iota_{T,n}=\sqrt{\frac{2k_BT}{\Phi_0\overline{I}_1}}\sqrt{\frac{2\pi}{\overline{\omega}_J\Delta t}}\hat{\eta},\quad\hat{\eta}\in\mathcal{N}\left(0,1\right).
\end{equation*}

To avoid stability issues of calculating the differential conductance, rather than taking thermal averages at each net bias current, a single sample of the thermal noise current was used at all net bias currents for each run, and then an average over runs was taken.

\renewcommand{\theequation}{B\arabic{equation}}
\section{Josephson Diode Effect\label{org:appendix:JDE}}
In this section, we derive the results for magnetic monodomain Josephson junctions assuming the effective field, $\overline{\mathbf{h}}\left(\varphi,\mathbf{m}_+\right)$, is small enough that its' effects can be treated linearly. That is, for small external magnetic fields, and weak coupling between the Josephson current and interfacial magnetization. Due to linearity, these results can easily be extended to the incoherent sum of magnetic monodomains.

\subsection{Linearized LLG Equations}
In the uncoupled limit, where the effective field is $\mathbf{h}\left(\varphi,\mathbf{m}_+\right)=0$, we have four equilibrium points, $\mathbf{m}_+^{(0)}=0$, $\mathbf{m}_-^{(0)}=\pm\hat{\mathbf{x}},\pm\hat{\mathbf{y}}$.

\begin{widetext}
\noindent
Linearizing the LLG equations in the vicinity of the easy $x$-axis equilibrium point,
\begin{align}
\frac{\diff}{\diff\left(\omega_Mt\right)}\begin{bmatrix}
m_{+,y}\\
m_{-,z}
\end{bmatrix}&=\frac{1}{1+\zeta_M^2}\begin{bmatrix}
-\zeta_M\eta^{-1} & \mp\eta\\
\pm\eta^{-1} & -\zeta_M\eta
\end{bmatrix}\begin{bmatrix}
m_{+,y}\\
m_{-,z}
\end{bmatrix}+\frac{1}{1+\zeta_M^2}\begin{bmatrix}
\zeta_M\\
\mp 1
\end{bmatrix}h_y\left(\varphi,\mathbf{m}_+\right)+\mathcal{O}\left(h^2\right),\label{aeq:LLG-linear}\\
\frac{\diff}{\diff\left(\omega_Mt\right)}\begin{bmatrix}
m_{+,z}\\
m_{-,y}
\end{bmatrix}&=\frac{1}{1+\zeta_M^2}\begin{bmatrix}
-\zeta_M\left(\eta^{-1}+\eta-\eta\kappa\right) & \pm\eta\kappa\\
\mp\left(\eta^{-1}+\eta-\eta\kappa\right) & -\zeta_M\eta\kappa
\end{bmatrix}\begin{bmatrix}
m_{+,z}\\
m_{-,y}
\end{bmatrix}+\mathcal{O}\left(h^2\right),\nonumber\\
\frac{\diff m_{+,x}}{\diff\left(\omega_Mt\right)}&=-\frac{\zeta_M}{1+\zeta_M^2}\left(\eta^{-1}-\eta\kappa\right)m_{+,x}+\mathcal{O}\left(h^2\right),\nonumber\\
\frac{\diff m_{-,x}}{\diff\left(\omega_Mt\right)}&=\mathcal{O}\left(h^2\right),\nonumber
\end{align}
we find that only $\left(m_{+,y},m_{-,z}\right)$ are directly forced by the effective field at linear order, and furthermore, only through $h_y\left(\varphi,\mathbf{m}_+\right)$. The other components remain at their equilibrium positions up to first-order. Similar linearized equations of motion can be obtained for easy $y$-axis equilibrium points.
\end{widetext}

\subsection{Linearized Static Solution of the LLG Equations}
For easy $x$-axis monodomains, if $h_y\left(\varphi,\mathbf{m}_+\right)$ is static, the linearized LLG equations can be solved as
\begin{align*}
m_{+,y}^\text{eq}&=\eta h_y\left(\varphi,m_{+,y}^\text{eq}\hat{\mathbf{y}}\right)+\mathcal{O}\left(h^2\right),\\
m_{-,z}^\text{eq}&=\mathcal{O}\left(h^2\right).
\end{align*}
Solving for $m_{+,y}^\text{eq}$, we can identify a magnetization-phase relation,
\begin{equation}
m_{+,y}^\text{eq}\left(\varphi\right)=\eta\left(\frac{B^\text{ext}_y}{B^M}+\alpha_y\Gamma\sin\varphi\right)+\mathcal{O}\left(h^2\right).
\label{aeq:MPR-linear-x}
\end{equation}
Substituting into the magnetization-unresolved current-phase relation, Eq.~\eqref{eq:CPR}, we have the static linearized magnetization-resolved effective current-phase relation, Eq.~\eqref{eq:effective-CPR}. This forms the basis of our understanding of the Josephson diode effect.

\renewcommand{\theequation}{C\arabic{equation}}
\section{Quasi-Static Shapiro Steps\label{org:appendix:SS}}
As we are in the overdamped limit ($\beta_c\rightarrow 0$), let us consider the RSJ-LLG dynamics. By considering dynamics far from magnetic resonance ($\omega_S,\omega_J\ll\omega_M$), we can take the adiabatic approximation of magnetization dynamics. As the free dynamics of magnetization are dissipative, they converge to the equilibrium magnetization, e.g. Eq.~\eqref{aeq:MPR-linear-x}. Substituting into the RSJ equation,
\begin{equation*}
\frac{\diff\varphi}{\diff(\omega_Jt)}=-\iota^\text{eff}(\varphi)+\bm{\alpha}\cdot\frac{\diff\mathbf{m}_+^\text{eq}}{\diff\varphi}\frac{\diff\varphi}{\diff(\omega_Jt)}+\iota_b(t).
\end{equation*}
Let us define $\tilde{\varphi}=\varphi-\bm{\alpha}\cdot\mathbf{m}_+^\text{eq}(\varphi)+\varphi_0^\text{eff}$. Then the RSJ equation can be rewritten as
\begin{equation*}
\frac{\diff\tilde{\varphi}}{\diff(\omega_Jt)}=-\tilde{\iota}^\text{eff}(\tilde{\varphi})+\iota_b(t),
\end{equation*}
where
\begin{align*}
\tilde{\iota}^\text{eff}(\tilde{\varphi})&=\sin(\tilde{\varphi}-\varphi_0^\text{eff})\\
&\qquad+\iota_2\sin\left(2\tilde{\varphi}+2\bm{\alpha}\cdot\mathbf{m}_+(\tilde{\varphi})-2\varphi_0^\text{eff}\right).
\end{align*}
Thus, due to the presence of the non-equilibrium contribution to the Josephson current, the current-phase relation that is reflected on in the Shapiro steps is actually $\tilde{\iota}^\text{eff}(\tilde{\varphi})$, not $\iota^\text{eff}(\varphi)$.

\begin{figure}[t!]
\centering
\includegraphics{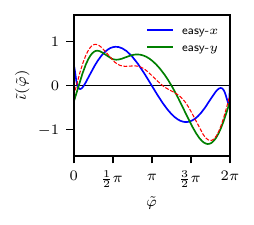}
\caption{\textbf{Non-equilibrium magnetization-resolved effective current-phase relation registered by the Shapiro step measurements.} Blue and green lines are the separate numerical simulations for easy $x$- and $y$-domains, and the red dashed line is the first-order approximation of the average of the two.}
\label{fig:M6_EffectiveNeqCPR}
\end{figure}

For easy $x$-axis monodomains, up to linear order in $h$,
\begin{align*}
\tilde{\iota}^\text{eff}(\tilde{\varphi})&=(1-\alpha_y^2\Gamma\eta\iota_2)\sin\left(\tilde{\varphi}-\varphi_0^\text{eff}\right)+\iota_2\sin 2\tilde{\varphi}\\
&\qquad+\alpha_y^2\Gamma\eta\iota_2\sin 3\tilde{\varphi}+\mathcal{O}(h^2),
\end{align*}
where $\varphi_0^\text{eff}$ is the same phase shift as from Eq.~\eqref{eq:effective-CPR}. Note that while the phase shift is the same, we find different amplitude renormalizations.

\renewcommand{\theequation}{D\arabic{equation}}
\section{Magnetic Resonance\label{org:appendix:MR}}
\subsection{Linearized Harmonic Solution of the LLG Equations and Magnetic Resonance}
Let us again consider easy $x$-axis monodomains and solve the linearized LLG equations, Eq.~\eqref{aeq:LLG-linear}, this time for dynamic $h_y\left(\varphi,\mathbf{m}_+\right)$. As a simplification, we assume $h_y\left(\varphi,\mathbf{m}_+\right)$ is given by harmonics of a base frequency $\omega$, i.e.
\begin{equation*}
h_y\left(t\right)=\sum_nh_ne^{in\omega t},
\end{equation*}
for some coefficients $\left(h_n\right)_n$. Note that this fails to describe motion with incommensurate combinations of frequencies or chaos. The linearized LLG equations can be solved as
\begin{align}
\label{aeq:linearized-LLG-dynamic-solution}
m_{+,y}\left(t\right)&=\sum_n\rho_nh_ne^{in\omega t}+\mathcal{O}(h^2),\\
m_{-,z}\left(t\right)&=\sum_n\tilde{\rho}_nh_ne^{in\omega t}+\mathcal{O}(h^2),\nonumber
\end{align}
where
\begin{align*}
\rho_n&=\frac{\eta\left(\frac{n\omega}{\tilde{\omega}_M}\right)^{-1}+i\frac{\zeta_M}{\sqrt{1+\zeta_M^2}}}{\left(\frac{n\omega}{\tilde{\omega}_M}\right)^{-1}-\left(\frac{n\omega}{\tilde{\omega}_M}\right)+i\sigma},\\
\tilde{\rho}_n&=\frac{\mp i\frac{1}{\sqrt{1+\zeta_M^2}}}{\left(\frac{n\omega}{\tilde{\omega}_M}\right)^{-1}-\left(\frac{n\omega}{\tilde{\omega}_M}\right)+i\sigma},
\end{align*}
and
\begin{equation*}
\tilde{\omega}_M=\frac{\omega_M}{\sqrt{1+\zeta_M^2}},\qquad\sigma=\frac{\zeta_M}{\sqrt{1+\zeta_M^2}}\left(\eta^{-1}+\eta\right).
\end{equation*}
When $\omega\approx\tilde{\omega}_M/n$, we have magnetic resonance, where $m_{+,y}(t)$ roughly attains maximum amplitude and dissipative phase lag relative to $h_y(t)$.

\subsection{DC Current-Voltage Characteristic}
Let us assume a harmonic solution for the steady-state superconducting phase. Solving Eq.~\eqref{eq:RCSJ-phase}, we can parameterize the superconducting phase and corresponding voltage as
\begin{align*}
\varphi(t)&=v_\text{DC}\omega_Jt+\sum_{n\neq 0}\varphi_ne^{inv_\text{DC}\omega_Jt},\\
v(t)&=v_\text{DC}+iv_\text{DC}\sum_{n\neq 0}n\varphi_ne^{inv_\text{DC}\omega_Jt},
\end{align*}
for some coefficients $\left(\varphi_n\right)_{n\neq 0}$. Substituting into Eq.~\eqref{eq:field}, we have the effective field up to linear order,
\begin{align*}
h_y(t)&=\frac{B_y^\text{ext}}{B^M}+\alpha_y\Gamma\sin\varphi+\mathcal{O}\left(h^2\right),\\
&=\frac{B_y^\text{ext}}{B^M}+\alpha_y\Gamma\sum_n\mathcal{S}_ne^{inv_\text{DC}\omega_Jt}+\mathcal{O}\left(h^2\right).
\end{align*}
Here $\mathcal{S}_n$ and $\mathcal{C}_n$ are the Fourier coefficients of the sine and cosine of $\varphi(t)$,
\begin{align}
\label{aeq:trigonometric-Fourier-coefficients}
\mathcal{S}_n&=\frac{S_{n-1}+S_{n+1}}{2}+\frac{C_{n-1}-C_{n+1}}{2i},\\
\mathcal{C}_n&=\frac{C_{n-1}+C_{n+1}}{2}-\frac{S_{n-1}-S_{n+1}}{2i},\nonumber
\end{align}
where
\begin{align*}
S_n\left[\left(\varphi_m\right)_{m\neq 0}\right]&=\sum_{r=0}^\infty\frac{(-1)^r}{(2r+1)!}\sum_{\substack{\left(m_i\right)_{i=1}^{2r+1}\::\\\forall m_i\neq 0,\\\sum_im_i=n}}\prod_{i=1}^{2r+1}\varphi_{m_i},\\
C_n\left[\left(\varphi_m\right)_{m\neq 0}\right]&=\sum_{r=0}^\infty\frac{(-1)^r}{(2r)!}\sum_{\substack{\left(m_i\right)_{i=1}^{2r}\::\\\forall m_i\neq 0,\\\sum_im_i=n}}\prod_{i=1}^{2r}\varphi_{m_i}.
\end{align*}
Substituting into Eq.~\eqref{aeq:linearized-LLG-dynamic-solution}, we have the aligned magnetization up to linear order,
\begin{equation*}
m_{+,y}\left(t\right)=\eta\frac{B_y^\text{ext}}{B^M}+\alpha_y\Gamma\sum_n\rho_n\mathcal{S}_ne^{inv_\text{DC}\omega_Jt}+\mathcal{O}\left(h^2\right).
\end{equation*}
Substituting into Eq.~\eqref{eq:CPR}, we have the equilibrium Josephson current up to linear order,
\begin{equation}
\iota(t)=\sum_n\iota_ne^{inv_\text{DC}\omega_Jt},
\label{aeq:linearized-DC-CPR}
\end{equation}
where
\begin{align*}
\iota_n&=\left(\mathcal{S}_n-\eta\alpha_y\frac{B_y^\text{ext}}{B^M}\mathcal{C}_n\right)\\
&\quad+2\sum_m\left(\iota_2-\frac{1}{2}\alpha_y^2\Gamma\rho_m\right)\mathcal{S}_m\mathcal{C}_{n-m}+\mathcal{O}\left(h^2\right).
\end{align*}
Substituting into Eq.~\eqref{eq:RCSJ-voltage}, we have the recursive relations,
\begin{equation}
\varphi_n=\frac{\beta_c^{-1}}{nv_\text{DC}-i\beta_c^{-1}}\left(\frac{\iota_n}{nv_\text{DC}}-i\alpha_y^2\Gamma\rho_n\mathcal{S}_n\right)+\mathcal{O}\left(h^2\right),
\label{aeq:linearized-DC-recursive}
\end{equation}
for $n\neq 0$ and the current-voltage characteristic,
\begin{equation}
\iota_b=v_\text{DC}+\iota_0-\alpha_y\eta\left(\frac{B_y^\text{ext}}{B^M}+\alpha_y\Gamma\mathcal{S}_0\right)+\mathcal{O}(h^2).
\label{aeq:linearized-DC-CVC}
\end{equation}

\subsection{Underdamped Limit}
In the underdamped limit ($\beta_c\rightarrow\infty$), Eq.~\eqref{aeq:linearized-DC-recursive} can be trivially solved as
\begin{equation*}
\varphi_n=\mathcal{O}(\beta_c^{-1})+\mathcal{O}(h^2).
\end{equation*}
Substituting into Eq.~\eqref{aeq:trigonometric-Fourier-coefficients}, we can write the Fourier coefficients of the sine and cosine of $\varphi(t)$ as
\begin{align*}
\mathcal{S}_n&=\begin{dcases}
\pm\frac{1}{2i} & n=\pm 1\\
0 & \text{otherwise}
\end{dcases}+\mathcal{O}(\beta_c^{-1})+\mathcal{O}(h^2),\\
\mathcal{C}_n&=\begin{dcases}
\frac{1}{2} & n=\pm 1\\
0 & \text{otherwise}
\end{dcases}+\mathcal{O}(\beta_c^{-1})+\mathcal{O}(h^2).
\end{align*}
Substituting into Eq.~\eqref{aeq:linearized-DC-CPR}, we can write $\iota_0$ as
\begin{equation*}
\iota_0=-\frac{1}{2}\alpha_y^2\Gamma\frac{\rho_{+1}-\rho_{-1}}{2i}+\mathcal{O}(\beta_c^{-1})+\mathcal{O}(h^2),
\end{equation*}
and substituting into Eq.~\eqref{aeq:linearized-DC-CVC}, identify the current-voltage characteristic,
\begin{equation*}
\iota_b=v_\text{DC}+\iota_0(v_\text{DC})-\alpha_y\eta\frac{B_y^\text{ext}}{B^M}+\mathcal{O}(\beta_c^{-1})+\mathcal{O}(h^2).
\end{equation*}
In terms of the voltage, we can rewrite $\iota_0(v_\text{DC})$ as
\begin{equation*}
\iota_0(v_\text{DC})=\frac{1}{2}\alpha_y^2\Gamma\eta\frac{1}{\sigma}\frac{\frac{1}{1+\eta^2}\left(\frac{v_\text{DC}}{v_\text{MR}}\right)+\frac{\eta^2}{1+\eta^2}\left(\frac{v_\text{DC}}{v_\text{MR}}\right)^{-1}}{\frac{1}{\sigma^2}\left[\left(\frac{v_\text{DC}}{v_\text{MR}}\right)^{-1}-\left(\frac{v_\text{DC}}{v_\text{MR}}\right)\right]^2+1},
\end{equation*}
where $v_\text{MR}=\tilde{\omega}_M/\omega_J$.

\bibliography{refs.bib}

\end{document}